\documentclass[twocolumn,english,aps,superscriptaddress,prb]{revtex4-2}

\usepackage[colorlinks=true,allcolors=blue]{hyperref}
\usepackage{array}
\usepackage[latin9]{inputenc}
\usepackage{amsmath}
\usepackage{amssymb}
\usepackage{graphicx}
\usepackage{babel}
\usepackage{mathrsfs}
\usepackage{amsfonts}
\usepackage{epstopdf}
\usepackage{multirow}
\usepackage{color}
\usepackage{natbib}
\usepackage{bm}
\usepackage{soul}
\usepackage{xcolor}

\DeclareMathOperator{\sgn}{sgn}
\DeclareMathOperator{\RE}{Re}
\DeclareMathOperator{\IM}{Im}

\begin{document}

\title{Probing Fermi sea topology via superconductivity in the presence of Berry curvature}

\author{Fan Yang}
\email{101013867@seu.edu.cn}
\affiliation{Key Laboratory of Quantum Materials and Devices of Ministry of Education, School of Physics, Southeast University, No.2 SEU Road, Nanjing, China 211189}

\begin{abstract}
    The topology of the Fermi sea can be probed by introducing superconductivity through proximity effect. In this paper, we show that if the Bloch bands have nonzero Berry curvature due to broken time-reversal symmetry and spin-orbit coupling, an $s$-wave superconductor coupled to metal through proximity effect can be used to realize a topological superconducting phase whose Chern number either equals the Euler characteristic of the Fermi sea or has the same parity. This is an alternative way to realize the Euler-Chern correspondence proposed previously by the author and collaborators. If the $s$-wave superconductor forms a Josephson $\pi$-junction, the Berry curvature can turn the Andreev bound states into a nonchiral Majorana wire. The ballistic transport of the Majorana wire states along the junction has the same properties as the dispersive Andreev bound states and can be used to probe the Euler characteristic. Therefore, the topological Andreev rectification effect remains valid. 
\end{abstract}

\maketitle

\section{Introduction}
The physical consequences of the Fermi sea topology in metals and superconductors have recently become a new frontier of condensed matter physics. 
The Fermi sea is a manifold with a boundary in the momentum space, and its topology can be described by the Euler characteristic $\chi_F$. Different from band topology which is defined by the twists of the wavefunction in the Brillouin zone, the Euler characteristic describes the topology of the geometric shape of the Fermi sea. Early discussions of the Fermi sea topology are given in the context of Lifshitz
transitions, where the change of the Fermi sea topology leads to a singularity in electronic compressibility \cite{Lifshitz60}. Later, it was shown that Lifshitz transitions also exist in superconductors \cite{Volovik17,Yerin2022,Yerin22}.
Recently, it was proposed that the Euler characteristic can be directly measured in metallic and superconducting phases.
As a generalization of the Landauer formula, the Euler characteristic determines a quantized $d+1$ terminal nonlinear ac conductance in $d$-dimensional ballistic metals and noninteracting atomic Fermi gases \cite{Kane22,Yang22QNL,PFZhang23}. In addition, it also dictates the multipartite entanglement entropy \cite{Tam22} and multipoint correlation function and its singularity in Fermi gases \cite{Tam24,Daix25,Tam26,Kane26}. The Euler characteristic even influences the physics of fully gapped superconductors.
When an $s$-wave Josephson $\pi$-junction is deposited on a 2D metal, the ballistic transport of the Andreev bound states along the junction has a quantized rectified conductance given by the Euler characteristic, and such effect is named topological Andreev rectification \cite{Tam23,tam2023topological}.
When an odd-parity pairing potential is introduced either intrinsically or through the proximity effect, we obtain a topological superconductor whose topological invariant can be linked to the Euler characteristic of the Fermi sea \cite{EulerChern,Jia24,Sato09b,Sato10}. This also implies that Lifshitz transitions in the metallic phase can lead to topological phase transitions in the superconducting phase \cite{Yang19,Yang21,Zhou22}.

These aforementioned results apply when the Fermi sea is formed by partially filling a trivial band without Berry curvature. Recently, the interplay between Fermi sea topology and band topology is attracting more attention. If the Fermi sea is formed by partially filled bands with nonzero Berry curvature, the ballistic $d+1$ terminal conductance remains quantized in homogeneous systems but the quantization breaks down once local potentials are introduced either by impurity in solids or external trap in atomic gases \cite{Yang26}. The quantum geometry of the Fermi sea can also be linked to the Euler characteristic via charge fluctuation \cite{Tam26Ryu}.

In this paper, we investigate whether the Euler characteristic can be probed in 2D superconductors when the partially filled Bloch bands have finite Berry curvature due to spin-orbit coupling and broken time-reversal symmetry. Note that these Bloch bands can be either trivial or topological. It is known that in this case, an $s$-wave superconductor can be topological \cite{Sato09,Sau10,Alicea10}. We utilize such mechanism and investigate how it affects the observation of Euler characteristic in superconductors. In particular, we answer two questions: (1) If the partially filled Bloch bands have finite Berry curvature, when does the Chern number of the superconducting phases equal the Euler characteristic? (2) How does the Berry curvature affect the topological Andreev rectification effect? 

\section{Euler-Chern correspondence with Berry curvature}
In 2D, the Euler characteristic of the Fermi sea is given by $\chi_F=N_e-N_h$, where $N_e$ and $N_h$ are the numbers of electron-like and hole-like Fermi pockets, respectively \cite{Kane22}. (Fermi seas bounded by two open Fermi surfaces have $\chi_F=0$.)
For Bloch bands without Berry curvature, an odd-parity time-reversal-breaking pairing potential $\Delta_{\bf k}=\Delta_R-i\Delta_I$ can lead to a topological superconducting phase. When the winding number of the fermion velocity ${\bf v}$ and the pairing vector ${\bf u}=(\Delta_R,\Delta_I)$ have the same winding number on each Fermi surface, the Chern number of the superconductor $C_\Delta$ and the Euler characteristic are the same $C_\Delta=\chi_F$. This is the Euler-Chern correspondence given in Ref. \cite{EulerChern}. For chiral $p$-wave pairing, if the energy spectrum is inversion symmetric,  we have a weak version $C_\Delta\equiv\chi_F\pmod2$.
However, odd-parity pairings are rare. This limits the experimental realization of this correspondence. 
On the other hand, when both Rashba spin-orbit coupling and a Zeeman field are present, it is known that we can obtain a topological superconducting phase with $s$-wave pairing \cite{Sato09,Sau10,Alicea10}. In this paper, we will show that this setup can also be used to realize the Euler-Chern correspondence.
Since metals with spin-orbit coupling and $s$-wave superconductors are more readily available, this opens another avenue for the realization of the Euler-Chern correspondence in experiments.

For metallic states with nonzero Berry curvature, we consider the following model with Rashba spin-orbit coupling and a momentum-dependent Zeeman term 
\begin{align}
    &\mathcal{H}_0=\sum_{\bf k}\psi_{\bf k}^\dagger H_0({\bf k})\psi_{\bf k},\\
    &H_0({\bf k})=(\epsilon_{\bf k}-\mu)+\lambda (d_x\sigma_y-d_y\sigma_x+d_z\sigma_z),
\end{align}
where $\psi_{\bf k}=(c_{\bf k\uparrow},c_{\bf k\downarrow})^T$ is a two-component spinor and $\sigma_{x,y,z}$ are Pauli matrices in the spin space. Furthermore, we will take $\epsilon_{\bf k}$ and $d_z$ to be even in ${\bf k}$, while $d_x$ and $d_y$ are odd in ${\bf k}$. In this case, the dispersion and Rashba terms are time-reversal invariant, and the Zeeman term breaks time-reversal symmetry $T=i\sigma_y K$. In addition, this Hamiltonian has an inversion symmetry $P=\sigma_z$, under which we have $P^{-1}H_0({\bf k})P=H_0(-{\bf k})$. This inversion symmetry guarantees an inversion symmetric energy spectrum, which is needed to realize the weak version of the Euler-Chern correspondence.

Let us consider an $s$-wave pairing from either intrinsic instability or the proximity effect $\mathcal{H}_\text{pair}=\sum_{\bf k}(\Delta c_{\bf k\uparrow}^\dagger c_{\bf -k\downarrow}^\dagger+\text{h.c.})$. We claim that when only one Bloch band crosses the Fermi level, a weak $s$-wave pairing that is much weaker than the strength of the spin-dependent terms at each Fermi surface $\Delta\ll \lambda d_{k_F}$ can be used to realize the Euler-Chern correspondence proposed in Ref. \cite{EulerChern}, where $d_{k_F}$ is the magnitude of ${\bf d}=(d_x,d_y,d_z)$ at the Fermi surface. 

When $\Delta\ll\lambda d_{k_F}$, the coupling between the two Bloch bands by the pairing term is strongly suppressed, and the topology of the superconducting phase can be analyzed by projecting the pairing terms onto each Bloch band.
The upper and lower bands have energy $\xi_{\bf k,\pm}=\epsilon_{\bf k}-\mu\pm\lambda d_{\bf k}$, where $d_{\bf k}=\sqrt{d_x^2+d_y^2+d_z^2}$. Let us first consider trivial Bloch bands. Without loss of generality, we take $d_z>0$ in the entire Brillouin zone and choose a global gauge for the eigenstates 
\begin{equation}
    \phi_{\bf k+}=\mathcal{N}
    \begin{pmatrix}
        d_{\bf k}+d_z\\
        id_x-d_y
    \end{pmatrix},
    \qquad
    \phi_{\bf k-}=\mathcal{N}
    \begin{pmatrix}
        id_x+d_y\\
        d_{\bf k}+d_z
    \end{pmatrix},
\end{equation}
where $\mathcal{N}=1/\sqrt{2d_{\bf k}(d_{\bf k}+d_z)}$. The creation operators of the upper and lower Bloch bands can then be defined as $a^\dagger_{\bf k,\pm}=\sum_{\sigma=\uparrow,\downarrow}\phi_{\bf k,\pm,\sigma}c^\dagger_{\bf k\sigma}$. 
For weak pairing potential, we can project the pairing term onto each Bloch band and neglect the interband pairing. The effective Hamiltonian for each band is
\begin{align}
    &\mathcal{H}_\pm=\sum_{\bf k}\xi_{\bf k,\pm}a^\dagger_{\bf k,\pm}a_{\bf k,\pm}+\sum_{\bf k}(\Delta_{\bf k,\pm} a^\dagger_{\bf k,\pm}a^\dagger_{\bf -k,\pm}+\text{h.c.}),\\
    &\Delta_{\bf k,\pm}=\Delta \phi_{\bf k,\pm,\uparrow}^*\phi_{\bf -k,\pm,\downarrow}^*=\frac{\Delta}{2d_{\bf k}}(\pm id_x+ d_y).    
\end{align}
Therefore, each band effectively has an odd-parity pairing that also breaks time-reversal symmetry. 

\begin{figure}
    \centering
    \includegraphics[width=\columnwidth]{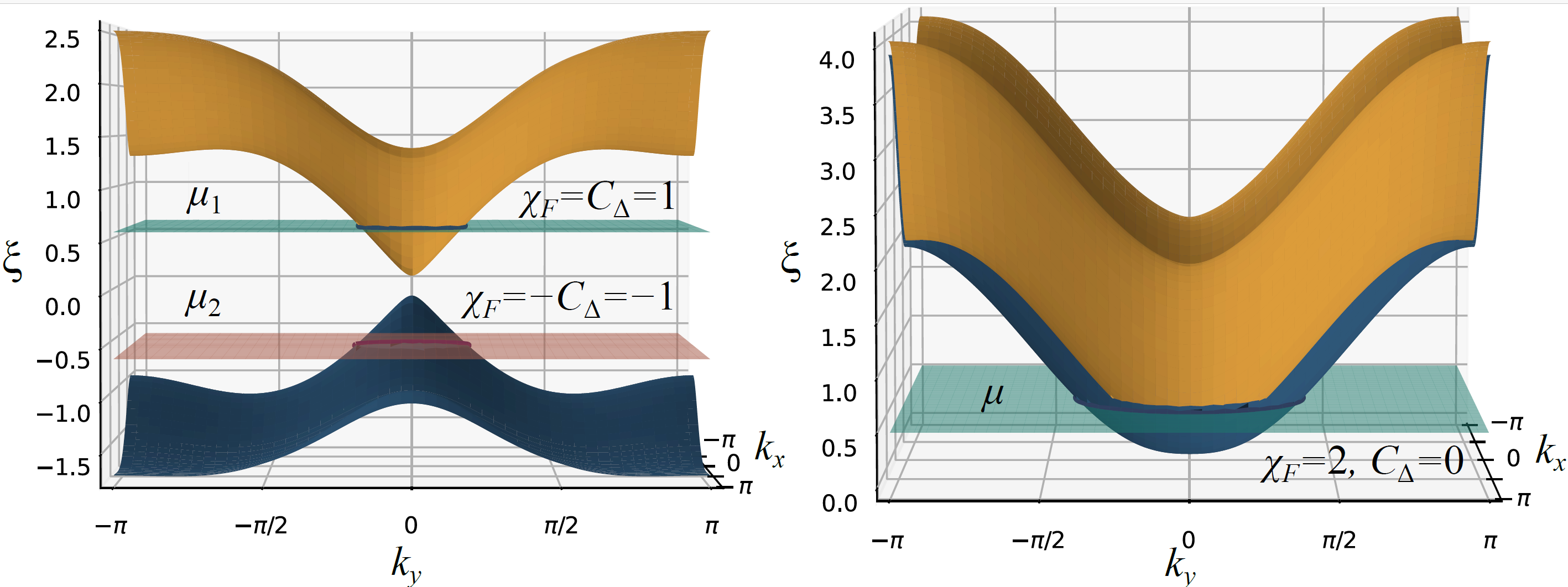}
    \caption{Illustration of the Fermi sea for metals with Rashba spin-orbit coupling and a Zeeman field. We take a square lattice with $\epsilon_{\bf k}=-t(\cos k_x+\cos k_y-2)$, $d_x=\sin k_x$, $d_y=\sin k_y$, $d_z=m+e(2-\cos k_x-\cos k_y)$. Left: $t=0.1$, $\lambda=1$, $m=0.1$, $e=0.5$. For $\mu_1=0.6$ ($\mu_2=-0.6)$, we have an electron (hole) pocket and $\chi_F=1$ ($\chi_F=-1$). The upper (lower) band has an effective $ip_x+p_y$ ($-ip_x+p_y$) pairing. 
    For weak pairing such as $\Delta=0.1$, at $\mu=\mu_1$, the $ip_x+p_y$ pairing results in a superconducting phase with Chern number $C_\Delta=1$, which realizes the Euler-Chern correspondence $\chi_F=C_\Delta$. 
    If we adiabatically tune $m$ to $m=-0.1$, the Bloch bands become topological but the superconducting gap remains open, and we still have $\chi_F=C_\Delta$. For the lower band, the $-ip_x+p_y$ pairing gives a Chern number that is the opposite of the  Euler characteristic $\chi_F=-C_\Delta=-1$ or the weak version of Euler-Chern correspondence $\chi_F\equiv C_\Delta \pmod2$. See Fig. \ref{fig:edge} for Majorana edge states.
    Right: $t=1$, $\lambda=0.2$, $m=-0.1$, $e=0.1$. For $\mu=0.5$, we have two electron pockets and $\chi_F=2$. In the weak pairing limit, the upper and lower bands are paired in $ip_x+p_y$ and $-ip_x+p_y$ channels, respectively, which yield opposite Chern numbers that cancel each other. Time-reversal symmetry is broken explicitly. The superconductor is trivial and cannot realize Euler-Chern correspondence. For small $m$ that does not lead topological phase transition in the superconducting phase, this applies to both topological Bloch bands ($m<0$) and trivial Bloch bands ($m>0$).}
    \label{fig:EulerChern}
\end{figure}

If only one of the two Bloch bands crosses the Fermi level, i.e., if we only have $\mathcal{H}_+$ or $\mathcal{H}_-$, the resultant superconducting phase belongs to class D \cite{Schnyder08,Kitaev09,Qi11,Sato17} and can be topological \cite{Sato09,Sau10,Alicea10}. For a conventional Rashba spin-orbit coupling on a square lattice, we have $d_x=\sin k_x$, $d_y=\sin k_y$ and the superconducting phase of the upper (lower) band is equivalent to a chiral $ip_x+p_y$ ($-ip_x+p_y$) superconductor \cite{Read00}. Following Ref. \cite{EulerChern}, the Euler characteristic $\chi_{F,\pm}$ of each Bloch band and the Chern number $C_{\Delta,\pm}$ of the superconducting phase associated with each band satisfy $\chi_{F,\pm}\equiv C_{\Delta,\pm} \pmod2$, since $\xi_{\bf k,\pm}$ is inversion symmetric. 
For an arbitrary Rashba coupling, we define a pairing vector field for each band ${\bf u}_\pm=(\Delta_{R,\pm},\Delta_{I,\pm})$, where $\Delta_{R,\pm}=\RE(\Delta_{\bf k,\pm})=\frac{\Delta}{2d_{\bf k}}d_y$ and $\Delta_{I,\pm}=-\IM(\Delta_{\bf k,\pm})=\mp\frac{\Delta}{2d_{\bf k}}d_x$. 
When the normal velocity ${\bf v}_{\bf k,\pm}=(1/\hbar)\nabla_{\bf k}\xi_{\bf k,\pm}$ and ${\bf u}_\pm$ have the same winding number on each Fermi surface, we have $\chi_{F,\pm}=C_{\Delta,\pm}$. This is the Euler-Chern correspondence given in Ref. \cite{EulerChern} (Fig \ref{fig:EulerChern}).

If both Bloch bands cross the Fermi level, as long as the pairing potential is much weaker than the strength of spin-dependent terms $\Delta\ll\lambda d_{k_F}$, we can neglect the interband pairing and write the effective Hamiltonian as $
\mathcal{H}=\mathcal{H}_-+\mathcal{H}_+$.
In this case, both the Euler characteristic and the Chern number are additive. Let us consider the situation when the energy splitting is much smaller than the bandwidth, i.e., the degenerate Fermi surfaces are split and their Fermi seas have the same Euler characteristic $\chi_{F,+}=\chi_{F,-}$. In this case, ${\bf u}_\pm$ have opposite winding numbers on each pair of the Fermi surfaces, resulting in opposite Chern numbers $C_{\Delta,+}=-C_{\Delta,-}$ \cite{EulerChern}. Therefore, we obtain a trivial superconductor with total Chern number zero, which cannot realize the Euler-Chern correspondence (Fig. \ref{fig:EulerChern}). 

If $d_z$ changes sign in the Brillouin zone, the Bloch bands become topological with Chern numbers $\pm C$ (not to be confused with Chern number of superconducting bands $C_{\Delta,\pm}$). The nonzero Chern numbers of the Bloch bands lead to a gauge obstruction in the eigenstate wavefunction, which is inherited by the projected pairing potential  $\Delta_{\bf k,\pm}$ in the single band effective theory. This gauge obstruction in the pairing potential was first discussed by Murakami and Nagaosa \cite{Murakami03} and later developed in Refs. \cite{Li-Haldane18,Lo22}. As a result, $\Delta_{\bf k,\pm}$ have a total vorticity of $\pm2C$. (This is in contrast with the chiral $p$-wave pairing which has zero total vorticity.) In 2D, these vortices are generically off the Fermi surface and we still have gapped topological superconductors. 
If we start with $d_z>0$ and $\chi_F=C_\Delta$ (or $\chi_F\equiv C_\Delta \pmod2$), when we adjust parameters in $d_z$ such that $d_z$ changes sign for different ${\bf k}$, as long as the superconducting gap does not close (i.e., no topological phase transitions in the superconducting phase) and the Fermi sea topology does not change, the Euler-Chern correspondence remains valid for these topological Bloch bands. 

In this case, it is easier to examine the complete Bogoliubov-de Gennes (BdG) Hamiltonian to find the Chern number, $\mathcal{H}_\text{BdG}=\frac{1}{2}\sum_{\bf k}\Psi_{\bf k}^\dagger H_\text{BdG}({\bf k})\Psi_{\bf k}$,
\begin{equation}\label{BdG}
    \begin{split}
        H_\text{BdG}({\bf k})=&(\epsilon_{\bf k}-\mu)\tau_z+\lambda (d_x\sigma_y\tau_z-d_y\sigma_x+d_z\sigma_z\tau_z)\\
        &-\Delta\sigma_y\tau_y,
    \end{split}    
\end{equation}
where $\Psi_{\bf k}=(c_{\bf k\uparrow},c_{\bf k\downarrow},c^\dagger_{\bf -k\uparrow},c^\dagger_{\bf -k\downarrow})^T$ and $\tau_{x,y,z}$ are Pauli matrices in the Nambu space.
The energy spectrum is given by 
\begin{align}
    &E_{\bf k}=\pm\sqrt{P\pm2Q}\\
    &P=(\epsilon_{\bf k}-\mu)^2+\lambda^2 d_{\bf k}^2+\Delta^2,\\
    &Q=\lambda\sqrt{(\epsilon_{\bf k}-\mu)^2 d_{\bf k}^2+\Delta^2 d_z^2}.
\end{align}
The superconducting gap closes at $P=2Q$, i.e.,
\begin{align}
    &[(\epsilon_{\bf k}-\mu)^2-\lambda^2 d_{\bf k}^2+\Delta^2]^2+4\lambda^2\Delta^2(d_x^2+d_y^2)=0, \\
    &\to d_x=d_y=0, \qquad \lambda^2 d_z^2=(\epsilon_{\bf k}-\mu)^2+\Delta^2.\label{gapclose}
\end{align}
This is the topological phase transition in superconductors discussed in Refs. \cite{Lutchyn10,Oreg10}.

\begin{figure}
    \centering
    \includegraphics[width=\columnwidth]{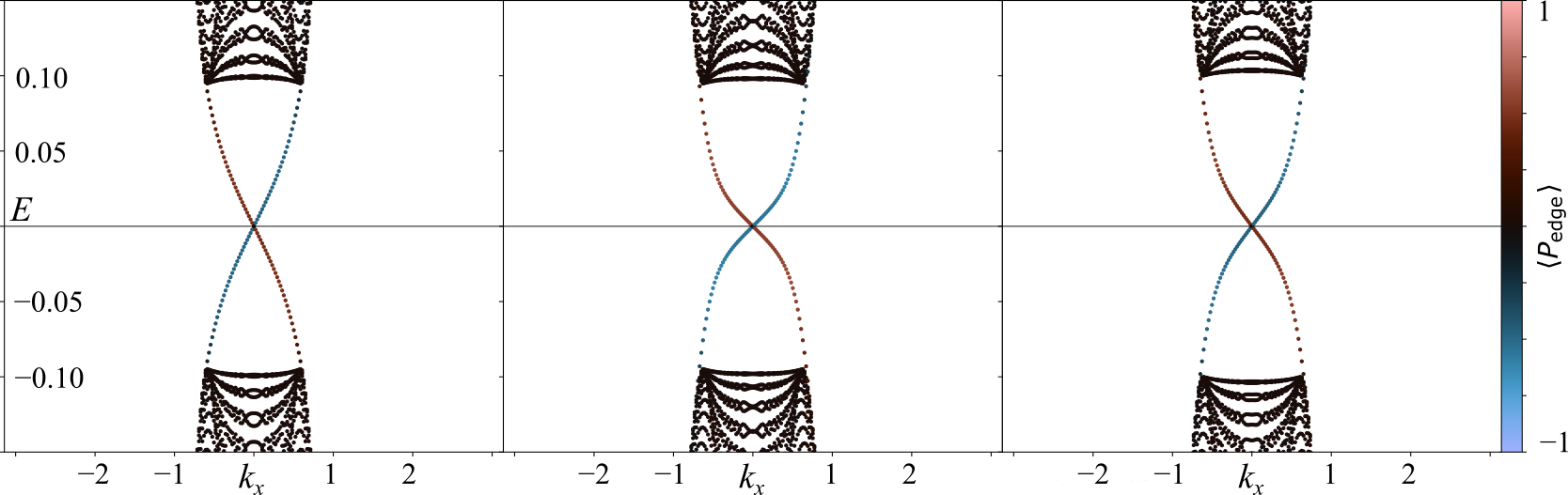}
    \caption{Low energy bulk states and Majorana edge states on a square lattice with open boundaries in the $y$-direction and $N_y=100$ sites. $t=0.1$, $\lambda=1$, $e=0.5$, and $\Delta=0.1$. (a) Upper trivial Bloch band $m=0.1$, $\mu=0.6$; (b) Lower trivial Bloch band $m=0.1$, $\mu=-0.6$; (c) Upper topological Bloch band $m=-0.1$, $\mu=0.6$. $\langle P_\text{edge}\rangle$ shows the degree of localization within two sites of top ($\langle P_\text{edge}\rangle=1$) and bottom ($\langle P_\text{edge}\rangle=-1$) edges. Bloch bands are trivial for $m>0$ and topological for $m<0$. For $\mu=0.6$, $m=\pm0.1$ give the same Chern number.}
    \label{fig:edge}
\end{figure}

As an illustration, we consider a square lattice with $\epsilon_{\bf k}=-t(\cos k_x+\cos k_y-2)$, $d_x=\sin k_x$, $d_y=\sin k_y$, and $d_z=m+e(2-\cos k_x-\cos k_y)$, $e>0$. The two Bloch bands are topological for $-4e<m<-2e$ and $-2e<m<0$ with opposite Chern numbers and trivial for $m>0$ or $m<-4e$ \cite{QWZ}. Let us start with trivial Bloch bands with $m=m_0>0$ and a chemical potential that only intersects with the upper band $\mu>\lambda m_0$, e.g. the upper band in the left panel of Fig. \ref{fig:EulerChern}. For weak $s$-wave pairing that does not couple the upper and lower Bloch bands, we get an effective $ip_x+p_y$ superconductor with $\chi_{F,+}=C_{\Delta,+}=1$. When we adiabatically tune $m$ to negative, the Bloch bands cross at $m=0$ and become topological, while the superconducting gap remains open until $m=m_0'<0$ satisfies Eq. (\ref{gapclose}). $\chi_F$ and $C_\Delta$ of the BdG Hamiltonian remain unchanged for a finite region in the parameter space even when the projected pairing potential has nonzero total vorticity and the Euler-Chern correspondence remains valid for topological Bloch bands for small negative $m>m'_0$ (Fig. \ref{fig:edge}). 

\section{Topological Andreev Rectification with Berry curvature}
Next, we show that the topological Andreev rectification effect along a long and narrow Josephson $\pi$-junction also applies to metallic states with nonzero Berry curvature. Let us first review this effect for Bloch bands without Berry curvature. In that case, the Andreev bound states disperse along the junction and form Landauer channels for 1D ballistic transport when the bias voltage is set below the superconducting gap. The difference in the number of electron-like and hole-like channels is given by the Euler characteristic of the Fermi sea. Therefore, in a 1D transport measurement along this junction driven by an ac bias voltage $V=V_0\sin\omega t$, $V_0>0$, one obtains a quantized rectified conductance proportional to the Euler characteristic $G_R=-\chi_F{e^2}/{(\pi h)}$, $\chi_F=\chi_{F,+}+\chi_{F,-}$. This effect was proposed, and its experimental setup was described, in Refs. \cite{Tam23,tam2023topological} and was named topological Andreev rectification. It is robust against time-reversal-invariant Rashba spin-orbit coupling.
We will consider the same experimental setup and geometry but with broken time-reversal symmetry and nonzero Berry curvature in the Bloch bands. We will restrict ourselves to ballistic transport in the zero temperature limit along a long and narrow junction $L\gg l_0\gg W$, with $l_0$ being the superconducting coherence length. We also assume transparent contacts between the superconductor and the metal and take the adiabatic limit in which all potentials vary smoothly compared with the Fermi wavelength. We consider weak pairing $k_F l_0\gg1$, such that the pairing gap does not change the Fermi sea topology. These are the same conditions used in Ref. \cite{Tam23}. Fig.\ref{fig:kwant} shows a schematic of the setup.

The Zeeman term breaks time-reversal symmetry and, together with the Rashba terms, leads to a finite Berry curvature in the Bloch bands. Following the previous section, the $s$-wave Josephson junction can induce a topological superconducting phase if only one Bloch band crosses the Fermi level. We assume the outer boundaries of the superconductor parallel to the junction to be grounded, such that the edge states there are drained and do not connect the two leads on either side of the junction (Fig.\ref{fig:kwant}). Chiral modes at the metal-superconductor interface perpendicular to the junction also do not connect the two leads. Therefore, only quantum channels localized inside the junction contribute to transport between the two leads.
In this case, the only difference is that dispersive Andreev bound states along the junction can be replaced by a 1D nonchiral Majorana wire, similar to the ones discussed in Refs. \cite{Fu08,Lutchyn10,Oreg10}. These Majorana wire states convert adiabatically to electrons (holes) for an electron (hole) pocket after propagating out of the junction into the metal. In this way, the Majorana wires form 1D Landauer channels, and the number of electron-like channels minus the number of hole-like channels equals the Euler characteristic $\chi_F=N_e-N_h$. Once the numbers of electron-like and hole-like channels are established, the Landauer transport calculations completely follow Ref. \cite{Tam23}. In the adiabatic limit, with a bias voltage $V$, the Landauer formula gives $G=(e^2/h)[N_e\theta(-V)+N_h\theta(V)]$, and an ac bias voltage $V=V_0\sin\omega t$ gives a quantized rectified conductance $G_R=- \chi_Fe^2/(\pi h)$. Therefore, the ballistic transport of Majorana wire states along the junction still probes the Euler characteristic of the Fermi sea. 

On the other hand, if the energy splitting of the Bloch bands is much smaller than the bandwidth and both Bloch bands cross the Fermi level with $\chi_{F,+}=\chi_{F,-}$, we have a trivial superconductor and dispersive Andreev bound states in the junction. In contrast to the time-reversal invariant case, where Andreev bound states deep inside the Fermi pockets are nearly degenerate, they are now split by the Zeeman term. The effect of the Zeeman term is perturbative, so the dispersions of Andreev bound states far outside the junction are almost unchanged and still merge with the bulk. As these Andreev states propagate out of the junction, they must convert to electrons or holes, dictated by their particle-hole character $\langle\tau_z\rangle$ far outside the Fermi pockets at positive energy \cite{tam2023topological}. Following the same adiabatic arguments, the particle-hole character of each Andreev bound state remains the same. So are the numbers of electron-like and hole-like Landauer channels formed by these Andreev states. Furthermore, because the rectified conductance only depends on the difference in the numbers of electron-like and hole-like channels, the topological Andreev rectification remains valid for weak Zeeman splitting. 

In the following, we will first illustrate our conclusions with a continuous model and then numerically verify them on a square lattice.
For the square lattice, we take $\epsilon_{\bf k}=-t(\cos k_x+\cos k_y-2)$, $d_x=\sin k_x$, $d_y=\sin k_y$, $d_z=m+e(2-\cos k_x-\cos k_y)$, and a junction width $W=0$. The BdG Hamiltonian is given in Eq. (\ref{BdG}) with $\Delta=\sgn(y)\Delta_0$. 
Similar to Refs. \cite{Tam23,tam2023topological}, the two ends of the junction are modeled by adiabatically reducing $\Delta_0$. In the following, we first establish the connection of our results with the original Andreev rectification at $W=0$ and $L\to\infty$. All other analysis for a narrow junction with finite $W$ and $L$ runs parallel and we will not repeat them. Then we simulate the set up in the square lattice with $W=0$ and $L=152$ sites in Kwant \cite{Kwant} and show the quantization of the rectified conductance. 

In the continuous limit, we take $d_x=k_x$, $d_y=k_y$, $d_z=m$, and $\epsilon_{\bf k}=ak^2$.
Let us first consider the case where both Bloch bands cross the Fermi level and the Zeeman term is much weaker than the pairing potential $\lambda m\ll \Delta_0$. 
The BdG Hamiltonian becomes
\begin{equation}\label{eq:continous}
\begin{split}
    H_\text{BdG}=&[a(k_x^2-\partial_y^2)-\mu]\tau_z+\lambda(k_x\sigma_y\tau_z+i\partial_y\sigma_x+m\sigma_z\tau_z)\\
    &-\sgn(y)\Delta_0\sigma_y\tau_y.
\end{split}
\end{equation}
At $m=0$, this Hamiltonian has a chiral symmetry $\Pi=\sigma_y\tau_x$ with $\{\Pi,H_\text{BdG}^{m=0}\}=0$ and a mirror symmetry $M=M_y\sigma_y\tau_z$ with $[M,H_\text{BdG}^{m=0}]=0$, where $M_y$ takes $y\mapsto-y$, and the Andreev bound states are solved in Ref. \cite{Tam23}. Deep inside the Fermi pockets, the Andreev bound states have energies $E\approx\pm|\Delta_0^2/(2\mu)|$, with particle-hole partners having opposite eigenvalues of $M$.
The Zeeman term breaks both chiral and mirror symmetries, and therefore mixes Andreev bound states. This splits their energies inside the Fermi pockets. For weak Zeeman term, the dispersions of the Andreev bound states far outside the Fermi pockets are virtually unchanged. Following Refs. \cite{Tam23,tam2023topological}, the particle-hole character of each Andreev bound state is defined as $\langle\tau_z\rangle$ far outside the Fermi pockets at positive energy. When the dispersion is almost unaffected by the Zeeman term outside the Fermi pockets, the Andreev states still merge with the bulk and the particle-hole character of each Andreev state remains the same. 
The effect of the Zeeman term is to slightly modify the dispersion of Andreev bound states without changing their numbers or particle-hole character.
Since these Andreev bound states function as 1D Landauer channels, and the rectified conductance only depends on the difference in the numbers of electron-like and hole-like channels, we conclude that the Andreev rectification effect is unaffected as long as $\delta\ll|eV_0|<\Delta_\text{gap}$, with $\delta$ being the lowest energy of the upper Andreev state inside the junction and $\Delta_\text{gap}$ being the superconducting gap.
The analytical perturbative calculation is tedious and not very illuminating. Therefore, we demonstrate this effect numerically in a square lattice.

\begin{figure}
    \centering
    \includegraphics[width=\columnwidth]{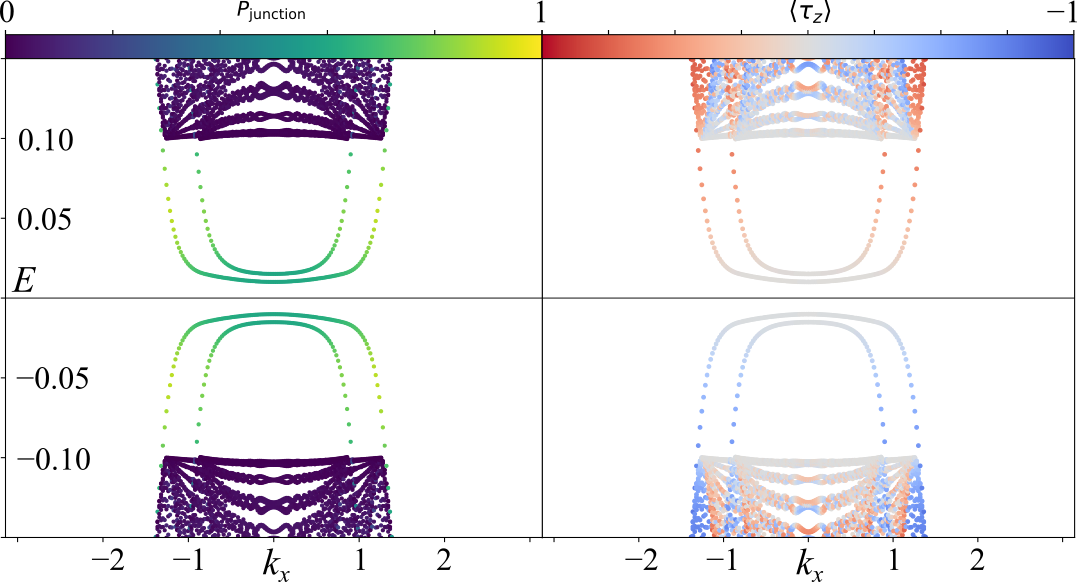}
    \caption{Low energy bulk states and Andreev bound states of an infinitely long Josephson $\pi$-junction when the Bloch bands have nonzero Berry curvature. We take $t=1$, $\lambda=0.2$, $m=-0.1$, $e=0.1$, $\mu=0.5$, $\Delta_0=0.1$, and zero junction width. The number of sites along $y$ direction is $N_y=100$. Left panel shows the degree of localization $\langle P_\text{junction}\rangle$ of each state within four sites on each side of the zero width junction. Right panel shows the particle-hole character $\langle\tau_z\rangle$ of each state.}
    \label{fig:andreev}
\end{figure}

We take $t=1$, $\lambda=0.2$, $m=-0.1$, $e=0.1$, $\mu=0.5$, and $\Delta_0=0.1$ (Fig. \ref{fig:andreev}). We have two convex electron pockets, each associated with one Bloch band. Inside the Fermi pocket, the energies of the Andreev bound states are much smaller than the superconducting gap and their energy splitting is proportional to $d_z$. The particle-hole character is $\langle\tau_z\rangle\to1$ far outside the Fermi pockets at positive energy. Therefore, the Andreev bound states are electron-like and convert to electrons outside the junction. This verifies that the particle-hole character of each Andreev bound state is unchanged by the Zeeman term.
Therefore, the original topological Andreev rectification effect still holds when Berry curvature is present. We emphasize that this result is valid for both trivial and topological Bloch bands for weak Zeeman term. For small $m$, the Bloch bands undergo a transition from trivial to topological as $m$ is tuned from positive to negative, but in this process the superconducting gap remains open. As long as the superconducting phase remains the same, the Andreev rectification effect is unaffected. 

In the opposite limit where only one Bloch band crosses the Fermi level, let us first consider a continuous model with a flatband $\epsilon_{\bf k}=0$, i.e., setting $a=0$ in Eq. (\ref{eq:continous}).
This is similar to the Fu-Kane superconductor-topological insulator-superconductor (STIS) junction \cite{Fu08}, and the key difference is that instead of the surface of a time-reversal topological insulator, we have a 2D metal with nonzero Berry curvature and broken time-reversal symmetry. Without loss of generality, we take $\mu>\lambda m>0$.
At $k_x=0$, the Hamiltonian has a chiral symmetry $\Pi'=\sigma_z\tau_y$ and we can find two normalized nonorthogonal Jackiw-Rebbi zero modes with $\Pi'\eta_\pm=-\eta_\pm$, 
\begin{align}
    &\eta_{\pm}=\zeta_\pm \sqrt{\frac{\Delta_0}{\lambda}} e^{-\Delta_0\frac{|y|}{\lambda}\mp i\frac y\lambda \sqrt{\mu^2-\lambda^2 m^2}}\\
    &\zeta_\pm=\sqrt{\frac{\mu+\lambda m}{4\mu}}
    \begin{pmatrix}
        1\\
        0
    \end{pmatrix}_\sigma\otimes
    \begin{pmatrix}
        1\\
        -i
    \end{pmatrix}_\tau
    \pm\sqrt{\frac{\mu-\lambda m}{4\mu}}
    \begin{pmatrix}
        0\\
        1
    \end{pmatrix}_\sigma\otimes
    \begin{pmatrix}
        1\\
        i
    \end{pmatrix}_\tau.
\end{align}
We can then choose the orthonormal states to be 
\begin{equation}
    \tilde{\eta}_\pm=\frac{\eta_+\pm\eta_-}{\sqrt{2(1\pm\alpha)}},\qquad \alpha=\frac{\lambda m}{\mu}\frac{\Delta_0^2}{\Delta_0^2+\mu^2-\lambda^2 m^2}.
\end{equation}
For small $k_x$, we have an effective 1D Hamiltonian for the localized states
\begin{equation}
    H'(k_x)=vk_xs_y,
    \quad 
    v=\frac{\lambda \Delta_0^2}{\sqrt{(\Delta_0^2+\mu^2)^2-\lambda^2 m^2\mu^2}},
\end{equation}
with $s_y$ being the antisymmetric Pauli matrix acting on the $\tilde{\eta}_{\pm}$ space. Therefore, we have a gapless nonchiral Majorana quantum wire along the $\pi$-junction. 
At higher energies, the spectrum of these localized states merges with the dispersion of the bulk outside the Fermi pockets, which is shown later in the numerics. We then numerically compute the particle-hole character $\langle\tau_z\rangle$ of these localized Majorana wire states in a lattice model and show that at positive energy  $\langle\tau_z\rangle\to1$ ($\langle\tau_z\rangle\to-1$) far outside an electron (hole) pocket. Then by the same adiabatic argument given in Ref. \cite{tam2023topological}, when we reduce the pairing potential $\Delta_0$ to zero, these localized states convert definitively to an electron (hole) for an electron (hole) pocket and act as electron-like (hole-like) channels for Landauer transport. 
In this way, the number of electron channels minus the number of hole channels equals the number of electron-like Fermi pockets minus the number of hole-like Fermi pockets, which is exactly the Euler characteristic in 2D $\chi_F=N_e-N_h$.
Therefore, the ballistic transport of these states under an ac bias voltage yields the same rectified conductance $G_R=-\chi_Fe^2/(\pi h)$ as the Andreev rectification effect.

\begin{figure}
    \centering
    \includegraphics[width=\columnwidth]{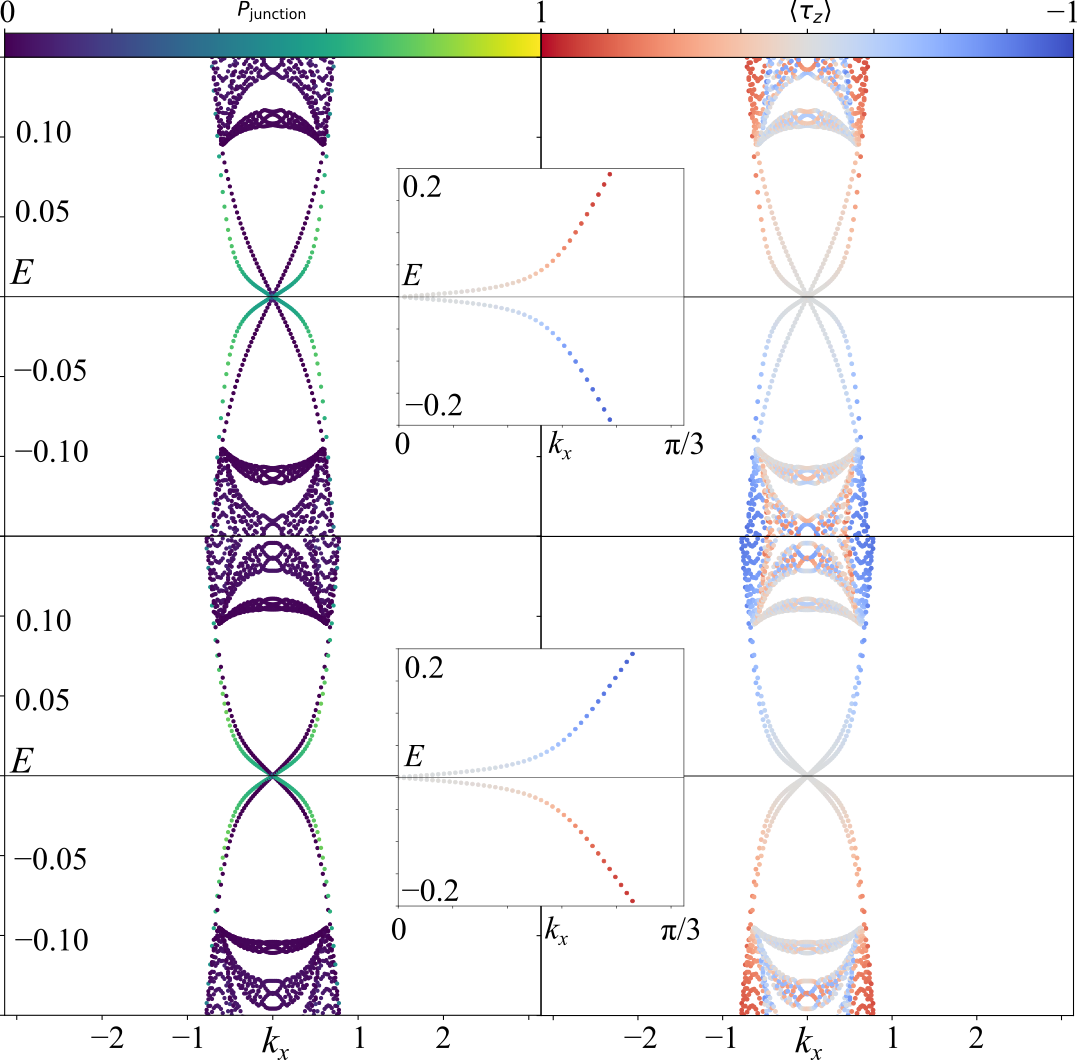}
    \caption{Low energy bulk states and localized Majorana states of an infinitely long Josephson $\pi$-junction. We take $t=0.1$, $\lambda=1.0$, $m=0.1$, $e=0.5$, $\mu=\pm0.6$, $\Delta_0=0.1$, and zero junction width. We choose open boundary condition in the $y$-direction with $N_y=100$ sites. Top panels have $\mu=0.6$, $\chi_F=C_\Delta=1$ and lower panels have $\mu=-0.6$, $\chi_F=-C_\Delta=-1$. Left panels show the degree of localization of each state within four sites on each side of the junction. The Majorana states with $\langle P_\text{junction}\rangle\approx0$ are the chiral Majorana edge states at each boundary. When the edges are grounded, these edge states are drained. The other pair of Majorana states are localized nonchiral Majorana wire inside the junction. Right panels show the particle-hole character $\langle\tau_z\rangle$ of each state. The insets show the particle-hole character of the junction-localized states. At positive energy, $\langle\tau_z\rangle\to1$ ($\langle\tau_z\rangle\to-1$) for an electron (hole) pocket far outside the pocket.}
    \label{fig:majorana}
\end{figure}

For the lattice model, we take $t=0.1$, $\lambda=1$, $m=0.1$, $e=0.5$, $\mu=\pm0.6$ and $\Delta_0=0.1$ (Fig. \ref{fig:majorana}). Using open boundary conditions in the $y$-direction, we see two pairs of localized Majorana states. One pair is located outside the junction. They are the chiral Majorana edge states of the topological superconductor, one on each edge as shown in Fig. \ref{fig:edge}. When these edges are grounded, these edge states are drained and do not contribute to the transport along the junction. The other pair is the nonchiral Majorana wire located inside the junction. Just like the Andreev bound states, the Majorana wire states merge with the bulk outside the Fermi pockets and their particle-hole characters are computed numerically. Outside the Fermi pockets, we have $\langle\tau_z\rangle\to1$ ($\langle\tau_z\rangle\to-1$) for an electron (hole) pocket at positive energy. By the same reasoning given in Refs. \cite{Tam23,tam2023topological}, as they propagate out of the junction, these Majorana wire states convert adiabatically into electrons (holes) for an electron (hole) pocket. In analogy to the Andreev bound states, we also name the Majorana wire states as electron-like (hole-like) if they convert to electrons (holes) outside the junction. These nonchiral Majorana wire states serve as electron-like and hole-like Landauer channels for ballistic transport and the difference in their numbers equals the Euler characteristic $\chi_F=N_e-N_h$. Therefore, the Andreev rectification effect still applies.

\begin{figure}
    \centering
    \includegraphics[width=\columnwidth]{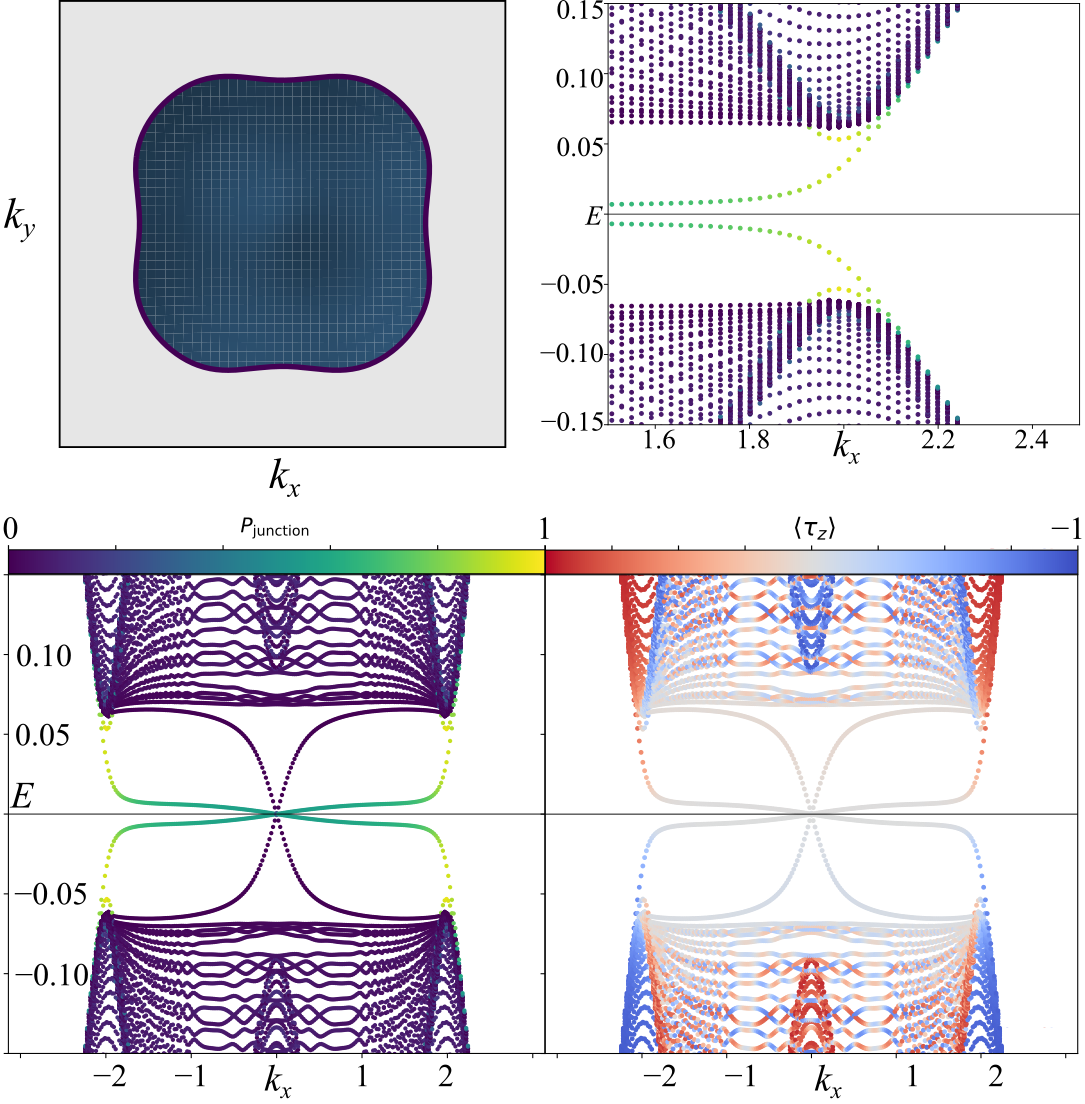}
    \caption{Low energy bulk states and localized Majorana states of an infinitely long Josephson $\pi$-junction. We take $t=0.8$, $\lambda=1$, $m=0.5$, $e=0.5$, $\mu=-0.4$, $\Delta_0=0.1$, and zero junction width. The Fermi level crosses the lower band and we have $\chi_F=-C_\Delta=1$. Top Left: We have a nonconvex electron-like Fermi pocket. Top Right: This leads to additional localized states near the edge of the Fermi pockets. The lowest energy $E_L$ of these additional localized states is below the superconducting gap. But we still have a finite range for bias voltage $|eV_0|<E_L$, where only the Majorana wire states contribute to the ballistic transport. Lower Left: The localization of each state. Lower Right: The number of Majorana wires and their particle-hole character outside the Fermi pockets $\langle\tau_z\rangle$ are the same as that of a convex Fermi pocket.}
    \label{fig:noncovex}
\end{figure}

\begin{figure}
    \centering
    \includegraphics[width=\columnwidth]{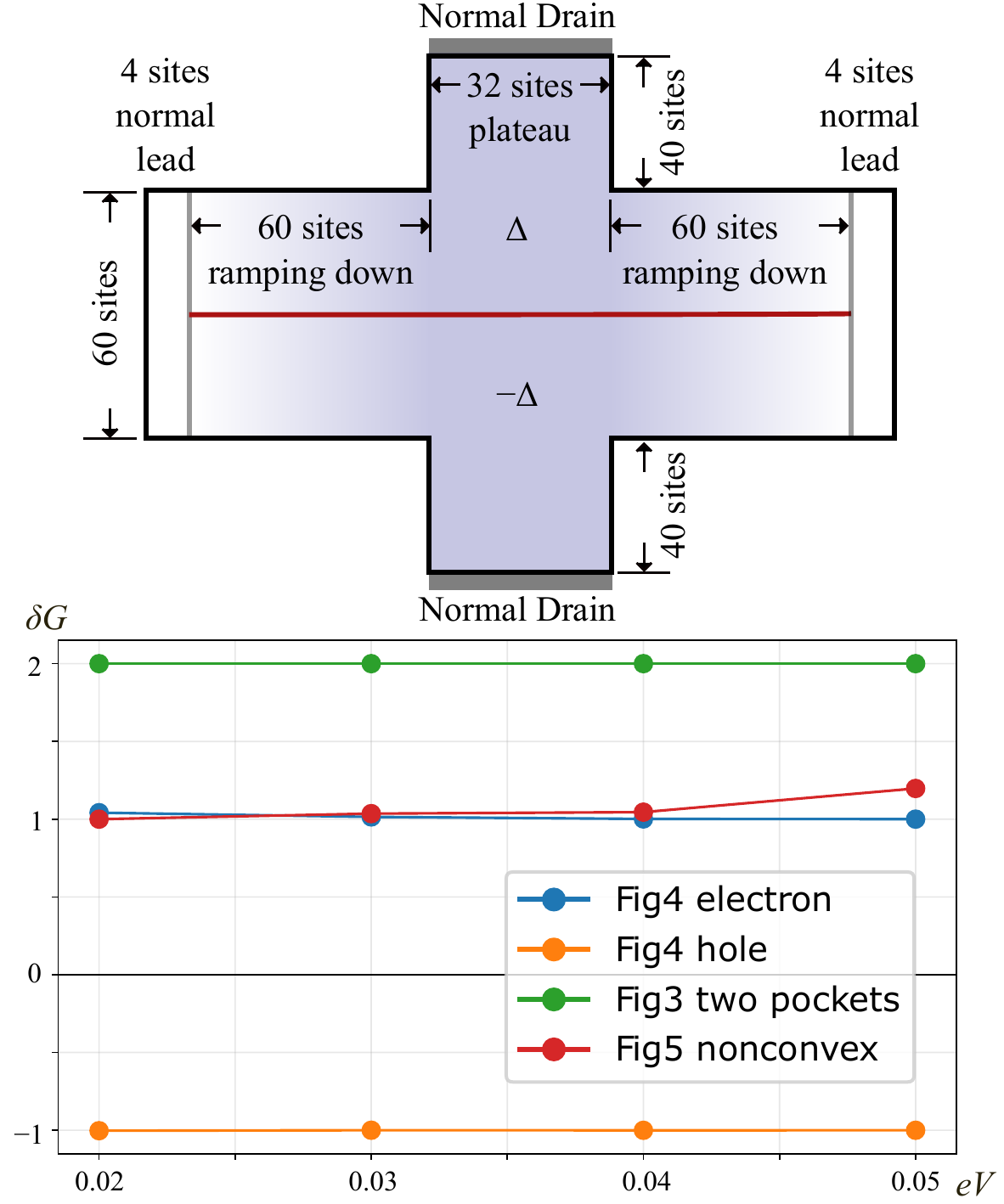}
    \caption{Kwant simulation results for each previous figure. Top: Lattice geometry used for Kwant simulations. Bottom: Numerical results for rectified conductance $\delta G=G(V)-G(-V)=\sgn(eV)\chi_F\frac{e^2}{h}$. We take $eV$ to be positive with $e<0$ being the signed electron charge. The conductance is well quantized to $\chi_Fe^2/h$ if $\delta,\delta'\ll|eV_0|<\Delta_\text{gap}$. $\Delta_\text{gap}\lesssim0.1$ for Figs. \ref{fig:andreev},\ref{fig:majorana} and $\Delta_\text{gap}\approx0.05$ for Fig. \ref{fig:noncovex}. $\delta\approx0.015$ for Fig. \ref{fig:andreev} and $\delta'=0$ for Figs. \ref{fig:majorana},\ref{fig:noncovex}. For the parameters in Fig. \ref{fig:noncovex}, $\delta G$ deviates from quantization at $eV=0.05$ because the energy is close to the lowest energy $E_L$ of the additional edge modes. We set disorder to zero to check the ballistic limit.}
    \label{fig:kwant}
\end{figure}

We further illustrate a nonconvex electron-like Fermi pocket in Fig. \ref{fig:noncovex}. The number of nonchiral Majorana wires and their particle-hole characters do not change. There exist additional localized states whose lowest energies $E_L$ are below the superconducting gap energy. However, there remains a finite range for the bias voltage $|eV_0|<E_L$, where only Majorana wires contribute to transport, and the Andreev rectification effect remains intact in this range.

We note that the quantized transport does not rely on the gaplessness of the Majorana wire. It only depends on the number of electron-like and hole-like channels in the junction. In fact, once the Majorana wire states become gapped, there is no longer a sharp distinction between the Majorana wire and the dispersive Andreev bound states; there should be a crossover between them. When the Majorana wire is gapped by perturbations breaking $\Pi'$, such as an in-plane magnetic field along $x$-direction or a deviation from $\pi$ phase shift across the junction, the conductance remains unchanged as long as we require the bias voltage to be $\delta'\ll |eV_0|<\Delta_\text{gap}$, with $\delta'$ being the gap in the Majorana wire and $\Delta_\text{gap}$ being the superconducting gap or the lowest energy of the additional localized states for the nonconvex Fermi surface.

For a more general case with multiple disconnected Fermi pockets, we can define a superconducting Chern number for each Fermi pocket in the weak pairing limit. The Chern number is given by the winding number of the vector field ${\bf u}_\pm$ on each Fermi surface \cite{EulerChern}. 
If this Chern number is zero, this Fermi pocket supports Andreev bound states. If this Chern number is $\pm1$ and there are no other Fermi pockets with opposite Chern number that overlap with it when projected on $k_x$, this Fermi pocket supports a nonchiral Majorana wire. When we have overlapping Fermi pockets projected on $k_x$ with opposite Chern numbers, like the one in Fig. \ref{fig:andreev}, the Majorana wire can be gapped out due to hybridization. If so, they effectively behave as Andreev bound states with Zeeman splitting. But in any case, the difference in the numbers of electron-like channels and hole-like channels equals the Euler characteristic. Therefore, for bias voltage $\delta,\delta'\ll|eV_0|<\Delta_\text{gap}$, the topological Andreev rectification effect applies to multiple Fermi pockets with Berry curvature. 
It should be noted that ${\bf u_\pm}$ is only well-defined if the Bloch bands are trivial. Therefore, for topological superconducting phase, we restrict the topological Andreev rectification to trivial Bloch bands. For trivial superconductors, there are no Majorana wire states, and topological Andreev rectification remains valid for both trivial and topological Bloch bands.

Finally, we simulate the transport in Kwant using the parameters in previous figures. The results are shown in Fig. \ref{fig:kwant}. 
To simplify the simulation, we use two opposite dc bias voltages instead of an ac input. We numerically compute the rectified conductance $\delta G=G(V)-G(-V)=\sgn(eV)\chi_F\frac{e^2}h$, which is equivalent to $G_R$ for a sinusoidal bias voltage. In the Kwant simulation, we have a junction of width $W=0$ and length $L=152$. The superconducting region has a plateau with $\Delta=\sgn(y)\Delta_0$, $\Delta_0=0.1$ for 32 sites along the $x$-direction. The plateau extends 70 sites on either side of the junction in the $y$-direction and connects to metallic drains. The pairing potential decreases to zero in a quintic smoothstep function over 60 sites along each side in the $x$-direction and extends uniformly for 30 sites on either side of the junction in the $y$-direction. Finally, there are 4 sites on each end of the junction in the $x$-direction as normal leads. When the bias voltage is well within the range $\delta,\delta'\ll|eV_0|<\Delta_\text{gap}$, we obtain a well quantized rectified conductance equal to $\chi_F e^2/h$ if we set disorder to zero.

\section{Conclusions}
In this paper, we analyzed how to probe the Euler characteristic of the Fermi sea via superconductivity when the Bloch bands have nonzero Berry curvature. The Bloch bands can be either trivial or topological. 
When the pairing potential is much smaller than the energy splitting due to spin-dependent terms at each Fermi surface and only one Bloch band crosses the Fermi level, the Berry curvature helps to realize a topological superconductor of D class. The Chern number of the superconducting phase and the Euler characteristic satisfy the Euler-Chern correspondence if the normal velocity $\bf{v}$ and the effective pairing vector $\bf u_\pm$ have the same winding number on each Fermi surface. Otherwise, they have the same parity if the spectrum is inversion symmetric. Although $\bf{u}_\pm$ is only well-defined for trivial Bloch bands, as long as there are no topological phase transitions in the superconducting phase, the Euler-Chern correspondence also holds for topological Bloch bands.
When an $s$-wave Josephson $\pi$-junction is deposited on the metal, the Andreev bound states can be turned into a nonchiral Majorana wire along the junction. These Majorana wire states function as Landauer channels and their particle-hole character is determined by the Euler characteristic of the local Fermi pocket. The total number of electron-like channels minus the number of hole-like channels equals the Euler characteristic of the Fermi sea. Therefore, assuming ballistic transport along a long and narrow junction, in the adiabatic limit, the rectified conductance is quantized by $\chi_F$. If the Bloch bands are trivial, Andreev rectification holds for both trivial and topological superconductors. If the Bloch bands are topological, it holds for trivial superconductors.

\begin{acknowledgments}
    This work is funded by the Basic Research Program of Jiangsu (Grant No. BK20251338).
\end{acknowledgments}

\bibliography{references}

\begin{thebibliography}{39}%
\makeatletter
\providecommand \@ifxundefined [1]{%
 \@ifx{#1\undefined}
}%
\providecommand \@ifnum [1]{%
 \ifnum #1\expandafter \@firstoftwo
 \else \expandafter \@secondoftwo
 \fi
}%
\providecommand \@ifx [1]{%
 \ifx #1\expandafter \@firstoftwo
 \else \expandafter \@secondoftwo
 \fi
}%
\providecommand \natexlab [1]{#1}%
\providecommand \enquote  [1]{``#1''}%
\providecommand \bibnamefont  [1]{#1}%
\providecommand \bibfnamefont [1]{#1}%
\providecommand \citenamefont [1]{#1}%
\providecommand \href@noop [0]{\@secondoftwo}%
\providecommand \href [0]{\begingroup \@sanitize@url \@href}%
\providecommand \@href[1]{\@@startlink{#1}\@@href}%
\providecommand \@@href[1]{\endgroup#1\@@endlink}%
\providecommand \@sanitize@url [0]{\catcode `\\12\catcode `\$12\catcode
  `\&12\catcode `\#12\catcode `\^12\catcode `\_12\catcode `\%12\relax}%
\providecommand \@@startlink[1]{}%
\providecommand \@@endlink[0]{}%
\providecommand \url  [0]{\begingroup\@sanitize@url \@url }%
\providecommand \@url [1]{\endgroup\@href {#1}{\urlprefix }}%
\providecommand \urlprefix  [0]{URL }%
\providecommand \Eprint [0]{\href }%
\providecommand \doibase [0]{https://doi.org/}%
\providecommand \selectlanguage [0]{\@gobble}%
\providecommand \bibinfo  [0]{\@secondoftwo}%
\providecommand \bibfield  [0]{\@secondoftwo}%
\providecommand \translation [1]{[#1]}%
\providecommand \BibitemOpen [0]{}%
\providecommand \bibitemStop [0]{}%
\providecommand \bibitemNoStop [0]{.\EOS\space}%
\providecommand \EOS [0]{\spacefactor3000\relax}%
\providecommand \BibitemShut  [1]{\csname bibitem#1\endcsname}%
\let\auto@bib@innerbib\@empty
\bibitem [{\citenamefont {Lifshitz}(1960)}]{Lifshitz60}%
  \BibitemOpen
  \bibfield  {author} {\bibinfo {author} {\bibfnamefont {I.~M.}\ \bibnamefont
  {Lifshitz}},\ }\bibfield  {title} {\bibinfo {title} {{Anomalies of Electron
  Characteristics of a Metal in the High Pressure Region}},\ }\href
  {http://www.jetp.ras.ru/cgi-bin/e/index/e/11/5/p1130?a=list} {\bibfield
  {journal} {\bibinfo  {journal} {J. Exp. Theor. Phys.}\ }\textbf {\bibinfo
  {volume} {11}},\ \bibinfo {pages} {1130} (\bibinfo {year}
  {1960})}\BibitemShut {NoStop}%
\bibitem [{\citenamefont {Volovik}(2017)}]{Volovik17}%
  \BibitemOpen
  \bibfield  {author} {\bibinfo {author} {\bibfnamefont {G.~E.}\ \bibnamefont
  {Volovik}},\ }\bibfield  {title} {\bibinfo {title} {{Topological Lifshitz
  transitions}},\ }\href {https://doi.org/10.1063/1.4974185} {\bibfield
  {journal} {\bibinfo  {journal} {Low Temp. Phys.}\ }\textbf {\bibinfo {volume}
  {43}},\ \bibinfo {pages} {47} (\bibinfo {year} {2017})}\BibitemShut {NoStop}%
\bibitem [{\citenamefont {Yerin}\ \emph
  {et~al.}(2022{\natexlab{a}})\citenamefont {Yerin}, \citenamefont {Petrillo},\
  and\ \citenamefont {Varlamov}}]{Yerin2022}%
  \BibitemOpen
  \bibfield  {author} {\bibinfo {author} {\bibfnamefont {Y.}~\bibnamefont
  {Yerin}}, \bibinfo {author} {\bibfnamefont {C.}~\bibnamefont {Petrillo}},\
  and\ \bibinfo {author} {\bibfnamefont {A.~A.}\ \bibnamefont {Varlamov}},\
  }\bibfield  {title} {\bibinfo {title} {The lifshitz nature of the transition
  between the gap and gapless states of a superconductor},\ }\href
  {https://doi.org/10.21468/SciPostPhysCore.5.1.009} {\bibfield  {journal}
  {\bibinfo  {journal} {SciPost Phys. Core}\ }\textbf {\bibinfo {volume} {5}},\
  \bibinfo {pages} {009} (\bibinfo {year} {2022}{\natexlab{a}})}\BibitemShut
  {NoStop}%
\bibitem [{\citenamefont {Yerin}\ \emph
  {et~al.}(2022{\natexlab{b}})\citenamefont {Yerin}, \citenamefont {Varlamov},\
  and\ \citenamefont {Petrillo}}]{Yerin22}%
  \BibitemOpen
  \bibfield  {author} {\bibinfo {author} {\bibfnamefont {Y.}~\bibnamefont
  {Yerin}}, \bibinfo {author} {\bibfnamefont {A.~A.}\ \bibnamefont
  {Varlamov}},\ and\ \bibinfo {author} {\bibfnamefont {C.}~\bibnamefont
  {Petrillo}},\ }\bibfield  {title} {\bibinfo {title} {Topological nature of
  the transition between the gap and the gapless superconducting states},\
  }\href {https://doi.org/10.1209/0295-5075/ac64b9} {\bibfield  {journal}
  {\bibinfo  {journal} {Europhys. Lett.}\ }\textbf {\bibinfo {volume} {138}},\
  \bibinfo {pages} {16005} (\bibinfo {year} {2022}{\natexlab{b}})}\BibitemShut
  {NoStop}%
\bibitem [{\citenamefont {Kane}(2022)}]{Kane22}%
  \BibitemOpen
  \bibfield  {author} {\bibinfo {author} {\bibfnamefont {C.~L.}\ \bibnamefont
  {Kane}},\ }\bibfield  {title} {\bibinfo {title} {{Quantized Nonlinear
  Conductance in Ballistic Metals}},\ }\href
  {https://doi.org/10.1103/PhysRevLett.128.076801} {\bibfield  {journal}
  {\bibinfo  {journal} {Phys. Rev. Lett.}\ }\textbf {\bibinfo {volume} {128}},\
  \bibinfo {pages} {076801} (\bibinfo {year} {2022})}\BibitemShut {NoStop}%
\bibitem [{\citenamefont {Yang}\ and\ \citenamefont {Zhai}(2022)}]{Yang22QNL}%
  \BibitemOpen
  \bibfield  {author} {\bibinfo {author} {\bibfnamefont {F.}~\bibnamefont
  {Yang}}\ and\ \bibinfo {author} {\bibfnamefont {H.}~\bibnamefont {Zhai}},\
  }\bibfield  {title} {\bibinfo {title} {Quantized {N}onlinear {T}ransport with
  {U}ltracold {A}toms},\ }\href {https://doi.org/10.22331/q-2022-11-10-857}
  {\bibfield  {journal} {\bibinfo  {journal} {{Quantum}}\ }\textbf {\bibinfo
  {volume} {6}},\ \bibinfo {pages} {857} (\bibinfo {year} {2022})}\BibitemShut
  {NoStop}%
\bibitem [{\citenamefont {Zhang}(2023)}]{PFZhang23}%
  \BibitemOpen
  \bibfield  {author} {\bibinfo {author} {\bibfnamefont {P.}~\bibnamefont
  {Zhang}},\ }\bibfield  {title} {\bibinfo {title} {Quantized topological
  response in trapped quantum gases},\ }\href
  {https://doi.org/10.1103/PhysRevA.107.L031305} {\bibfield  {journal}
  {\bibinfo  {journal} {Phys. Rev. A}\ }\textbf {\bibinfo {volume} {107}},\
  \bibinfo {pages} {L031305} (\bibinfo {year} {2023})}\BibitemShut {NoStop}%
\bibitem [{\citenamefont {Tam}\ \emph {et~al.}(2022)\citenamefont {Tam},
  \citenamefont {Claassen},\ and\ \citenamefont {Kane}}]{Tam22}%
  \BibitemOpen
  \bibfield  {author} {\bibinfo {author} {\bibfnamefont {P.~M.}\ \bibnamefont
  {Tam}}, \bibinfo {author} {\bibfnamefont {M.}~\bibnamefont {Claassen}},\ and\
  \bibinfo {author} {\bibfnamefont {C.~L.}\ \bibnamefont {Kane}},\ }\bibfield
  {title} {\bibinfo {title} {Topological multipartite entanglement in a {F}ermi
  liquid},\ }\href {https://doi.org/10.1103/PhysRevX.12.031022} {\bibfield
  {journal} {\bibinfo  {journal} {Phys. Rev. X}\ }\textbf {\bibinfo {volume}
  {12}},\ \bibinfo {pages} {031022} (\bibinfo {year} {2022})}\BibitemShut
  {NoStop}%
\bibitem [{\citenamefont {Tam}\ and\ \citenamefont {Kane}(2024)}]{Tam24}%
  \BibitemOpen
  \bibfield  {author} {\bibinfo {author} {\bibfnamefont {P.~M.}\ \bibnamefont
  {Tam}}\ and\ \bibinfo {author} {\bibfnamefont {C.~L.}\ \bibnamefont {Kane}},\
  }\bibfield  {title} {\bibinfo {title} {Topological density correlations in a
  fermi gas},\ }\href {https://doi.org/10.1103/PhysRevB.109.035413} {\bibfield
  {journal} {\bibinfo  {journal} {Phys. Rev. B}\ }\textbf {\bibinfo {volume}
  {109}},\ \bibinfo {pages} {035413} (\bibinfo {year} {2024})}\BibitemShut
  {NoStop}%
\bibitem [{\citenamefont {Daix}\ \emph {et~al.}(2025)\citenamefont {Daix},
  \citenamefont {Tam}, \citenamefont {Dixmerias}, \citenamefont {Verstraten},
  \citenamefont {de~Jongh}, \citenamefont {Peaudecerf}, \citenamefont {Kane},\
  and\ \citenamefont {Yefsah}}]{Daix25}%
  \BibitemOpen
  \bibfield  {author} {\bibinfo {author} {\bibfnamefont {C.}~\bibnamefont
  {Daix}}, \bibinfo {author} {\bibfnamefont {P.~M.}\ \bibnamefont {Tam}},
  \bibinfo {author} {\bibfnamefont {M.}~\bibnamefont {Dixmerias}}, \bibinfo
  {author} {\bibfnamefont {J.}~\bibnamefont {Verstraten}}, \bibinfo {author}
  {\bibfnamefont {T.}~\bibnamefont {de~Jongh}}, \bibinfo {author}
  {\bibfnamefont {B.}~\bibnamefont {Peaudecerf}}, \bibinfo {author}
  {\bibfnamefont {C.~L.}\ \bibnamefont {Kane}},\ and\ \bibinfo {author}
  {\bibfnamefont {T.}~\bibnamefont {Yefsah}},\ }\bibfield  {title} {\bibinfo
  {title} {Probing the fermi sea topology in a quantum gas},\ }\href@noop {}
  {\bibfield  {journal} {\bibinfo  {journal} {arXiv:2511.23353}\ } (\bibinfo
  {year} {2025})}\BibitemShut {NoStop}%
\bibitem [{\citenamefont {Tam}\ and\ \citenamefont {Kane}(2026)}]{Tam26}%
  \BibitemOpen
  \bibfield  {author} {\bibinfo {author} {\bibfnamefont {P.~M.}\ \bibnamefont
  {Tam}}\ and\ \bibinfo {author} {\bibfnamefont {C.~L.}\ \bibnamefont {Kane}},\
  }\bibfield  {title} {\bibinfo {title} {Singular three-point density
  correlations in two-dimensional fermi liquids},\ }\href
  {https://doi.org/10.1103/fq7x-srrg} {\bibfield  {journal} {\bibinfo
  {journal} {Phys. Rev. Lett.}\ }\textbf {\bibinfo {volume} {137}},\ \bibinfo
  {pages} {096504} (\bibinfo {year} {2026})}\BibitemShut {NoStop}%
\bibitem [{\citenamefont {Kane}(2026)}]{Kane26}%
  \BibitemOpen
  \bibfield  {author} {\bibinfo {author} {\bibfnamefont {C.~L.}\ \bibnamefont
  {Kane}},\ }\bibfield  {title} {\bibinfo {title} {Three-point density
  correlations in a weakly interacting two-dimensional fermi liquid},\ }\href
  {https://doi.org/10.1103/f5g9-4xly} {\bibfield  {journal} {\bibinfo
  {journal} {Phys. Rev. B}\ }\textbf {\bibinfo {volume} {114}},\ \bibinfo
  {pages} {105133} (\bibinfo {year} {2026})}\BibitemShut {NoStop}%
\bibitem [{\citenamefont {Tam}\ and\ \citenamefont {Kane}(2023)}]{Tam23}%
  \BibitemOpen
  \bibfield  {author} {\bibinfo {author} {\bibfnamefont {P.~M.}\ \bibnamefont
  {Tam}}\ and\ \bibinfo {author} {\bibfnamefont {C.~L.}\ \bibnamefont {Kane}},\
  }\bibfield  {title} {\bibinfo {title} {{Probing Fermi Sea Topology by Andreev
  State Transport}},\ }\href {https://doi.org/10.1103/PhysRevLett.130.096301}
  {\bibfield  {journal} {\bibinfo  {journal} {Phys. Rev. Lett.}\ }\textbf
  {\bibinfo {volume} {130}},\ \bibinfo {pages} {096301} (\bibinfo {year}
  {2023})}\BibitemShut {NoStop}%
\bibitem [{\citenamefont {Tam}\ \emph {et~al.}(2023)\citenamefont {Tam},
  \citenamefont {De~Beule},\ and\ \citenamefont {Kane}}]{tam2023topological}%
  \BibitemOpen
  \bibfield  {author} {\bibinfo {author} {\bibfnamefont {P.~M.}\ \bibnamefont
  {Tam}}, \bibinfo {author} {\bibfnamefont {C.}~\bibnamefont {De~Beule}},\ and\
  \bibinfo {author} {\bibfnamefont {C.~L.}\ \bibnamefont {Kane}},\ }\bibfield
  {title} {\bibinfo {title} {Topological {A}ndreev rectification},\ }\href
  {https://doi.org/10.1103/PhysRevB.107.245422} {\bibfield  {journal} {\bibinfo
   {journal} {Phys. Rev. B}\ }\textbf {\bibinfo {volume} {107}},\ \bibinfo
  {pages} {245422} (\bibinfo {year} {2023})}\BibitemShut {NoStop}%
\bibitem [{\citenamefont {Yang}\ \emph {et~al.}(2023)\citenamefont {Yang},
  \citenamefont {Li},\ and\ \citenamefont {Li}}]{EulerChern}%
  \BibitemOpen
  \bibfield  {author} {\bibinfo {author} {\bibfnamefont {F.}~\bibnamefont
  {Yang}}, \bibinfo {author} {\bibfnamefont {X.}~\bibnamefont {Li}},\ and\
  \bibinfo {author} {\bibfnamefont {C.}~\bibnamefont {Li}},\ }\bibfield
  {title} {\bibinfo {title} {Euler-chern correspondence via topological
  superconductivity},\ }\href
  {https://doi.org/10.1103/PhysRevResearch.5.033073} {\bibfield  {journal}
  {\bibinfo  {journal} {Phys. Rev. Res.}\ }\textbf {\bibinfo {volume} {5}},\
  \bibinfo {pages} {033073} (\bibinfo {year} {2023})}\BibitemShut {NoStop}%
\bibitem [{\citenamefont {Jia}(2025)}]{Jia24}%
  \BibitemOpen
  \bibfield  {author} {\bibinfo {author} {\bibfnamefont {W.}~\bibnamefont
  {Jia}},\ }\bibfield  {title} {\bibinfo {title} {Generic reduction theory for
  fermi sea topology in metallic systems},\ }\href
  {https://doi.org/10.1103/PhysRevB.111.155115} {\bibfield  {journal} {\bibinfo
   {journal} {Phys. Rev. B}\ }\textbf {\bibinfo {volume} {111}},\ \bibinfo
  {pages} {155115} (\bibinfo {year} {2025})}\BibitemShut {NoStop}%
\bibitem [{\citenamefont {Sato}(2009)}]{Sato09b}%
  \BibitemOpen
  \bibfield  {author} {\bibinfo {author} {\bibfnamefont {M.}~\bibnamefont
  {Sato}},\ }\bibfield  {title} {\bibinfo {title} {Topological properties of
  spin-triplet superconductors and {F}ermi surface topology in the normal
  state},\ }\href {https://doi.org/10.1103/PhysRevB.79.214526} {\bibfield
  {journal} {\bibinfo  {journal} {Phys. Rev. B}\ }\textbf {\bibinfo {volume}
  {79}},\ \bibinfo {pages} {214526} (\bibinfo {year} {2009})}\BibitemShut
  {NoStop}%
\bibitem [{\citenamefont {Sato}(2010)}]{Sato10}%
  \BibitemOpen
  \bibfield  {author} {\bibinfo {author} {\bibfnamefont {M.}~\bibnamefont
  {Sato}},\ }\bibfield  {title} {\bibinfo {title} {Topological odd-parity
  superconductors},\ }\href {https://doi.org/10.1103/PhysRevB.81.220504}
  {\bibfield  {journal} {\bibinfo  {journal} {Phys. Rev. B}\ }\textbf {\bibinfo
  {volume} {81}},\ \bibinfo {pages} {220504(R)} (\bibinfo {year}
  {2010})}\BibitemShut {NoStop}%
\bibitem [{\citenamefont {Yang}\ \emph {et~al.}(2019)\citenamefont {Yang},
  \citenamefont {Jiang},\ and\ \citenamefont {Zhou}}]{Yang19}%
  \BibitemOpen
  \bibfield  {author} {\bibinfo {author} {\bibfnamefont {F.}~\bibnamefont
  {Yang}}, \bibinfo {author} {\bibfnamefont {S.-J.}\ \bibnamefont {Jiang}},\
  and\ \bibinfo {author} {\bibfnamefont {F.}~\bibnamefont {Zhou}},\ }\bibfield
  {title} {\bibinfo {title} {Robust cusps near topological phase transitions:
  Signatures of {M}ajorana fermions and interactions with fluctuations},\
  }\href {https://doi.org/10.1103/PhysRevB.100.054508} {\bibfield  {journal}
  {\bibinfo  {journal} {Phys. Rev. B}\ }\textbf {\bibinfo {volume} {100}},\
  \bibinfo {pages} {054508} (\bibinfo {year} {2019})}\BibitemShut {NoStop}%
\bibitem [{\citenamefont {Yang}\ and\ \citenamefont {Zhou}(2021)}]{Yang21}%
  \BibitemOpen
  \bibfield  {author} {\bibinfo {author} {\bibfnamefont {F.}~\bibnamefont
  {Yang}}\ and\ \bibinfo {author} {\bibfnamefont {F.}~\bibnamefont {Zhou}},\
  }\bibfield  {title} {\bibinfo {title} {Topological quantum criticality in
  superfluids and superconductors: Surface criticality, thermal properties, and
  {L}ifshitz {M}ajorana fields},\ }\href
  {https://doi.org/10.1103/PhysRevB.103.205126} {\bibfield  {journal} {\bibinfo
   {journal} {Phys. Rev. B}\ }\textbf {\bibinfo {volume} {103}},\ \bibinfo
  {pages} {205126} (\bibinfo {year} {2021})}\BibitemShut {NoStop}%
\bibitem [{\citenamefont {Zhou}(2022)}]{Zhou22}%
  \BibitemOpen
  \bibfield  {author} {\bibinfo {author} {\bibfnamefont {F.}~\bibnamefont
  {Zhou}},\ }\bibfield  {title} {\bibinfo {title} {Topological quantum critical
  points in strong coupling limits: Global symmetries and strongly interacting
  {M}ajorana fermions},\ }\href {https://doi.org/10.1103/PhysRevB.105.014503}
  {\bibfield  {journal} {\bibinfo  {journal} {Phys. Rev. B}\ }\textbf {\bibinfo
  {volume} {105}},\ \bibinfo {pages} {014503} (\bibinfo {year}
  {2022})}\BibitemShut {NoStop}%
\bibitem [{\citenamefont {Yang}\ and\ \citenamefont {Li}(2026)}]{Yang26}%
  \BibitemOpen
  \bibfield  {author} {\bibinfo {author} {\bibfnamefont {F.}~\bibnamefont
  {Yang}}\ and\ \bibinfo {author} {\bibfnamefont {X.}~\bibnamefont {Li}},\
  }\bibfield  {title} {\bibinfo {title} {Quantized nonlinear transport and its
  breakdown in fermi gases with berry curvature},\ }\href
  {https://doi.org/10.1103/kfwv-7wh4} {\bibfield  {journal} {\bibinfo
  {journal} {Phys. Rev. B}\ }\textbf {\bibinfo {volume} {113}},\ \bibinfo
  {pages} {075431} (\bibinfo {year} {2026})}\BibitemShut {NoStop}%
\bibitem [{\citenamefont {Tam}\ \emph {et~al.}(2026)\citenamefont {Tam},
  \citenamefont {Sheffer}, \citenamefont {Wu}, \citenamefont {Haldane},\ and\
  \citenamefont {Ryu}}]{Tam26Ryu}%
  \BibitemOpen
  \bibfield  {author} {\bibinfo {author} {\bibfnamefont {P.~M.}\ \bibnamefont
  {Tam}}, \bibinfo {author} {\bibfnamefont {Y.}~\bibnamefont {Sheffer}},
  \bibinfo {author} {\bibfnamefont {X.-C.}\ \bibnamefont {Wu}}, \bibinfo
  {author} {\bibfnamefont {F.~D.~M.}\ \bibnamefont {Haldane}},\ and\ \bibinfo
  {author} {\bibfnamefont {S.}~\bibnamefont {Ryu}},\ }\bibfield  {title}
  {\bibinfo {title} {Fermi surface geometry from charge fluctuations in
  three-dimensional metals},\ }\href@noop {} {\bibfield  {journal} {\bibinfo
  {journal} {arXiv:2605.13951}\ } (\bibinfo {year} {2026})}\BibitemShut
  {NoStop}%
\bibitem [{\citenamefont {Sato}\ \emph {et~al.}(2009)\citenamefont {Sato},
  \citenamefont {Takahashi},\ and\ \citenamefont {Fujimoto}}]{Sato09}%
  \BibitemOpen
  \bibfield  {author} {\bibinfo {author} {\bibfnamefont {M.}~\bibnamefont
  {Sato}}, \bibinfo {author} {\bibfnamefont {Y.}~\bibnamefont {Takahashi}},\
  and\ \bibinfo {author} {\bibfnamefont {S.}~\bibnamefont {Fujimoto}},\
  }\bibfield  {title} {\bibinfo {title} {Non-abelian topological order in
  $s$-wave superfluids of ultracold fermionic atoms},\ }\href
  {https://doi.org/10.1103/PhysRevLett.103.020401} {\bibfield  {journal}
  {\bibinfo  {journal} {Phys. Rev. Lett.}\ }\textbf {\bibinfo {volume} {103}},\
  \bibinfo {pages} {020401} (\bibinfo {year} {2009})}\BibitemShut {NoStop}%
\bibitem [{\citenamefont {Sau}\ \emph {et~al.}(2010)\citenamefont {Sau},
  \citenamefont {Lutchyn}, \citenamefont {Tewari},\ and\ \citenamefont
  {Das~Sarma}}]{Sau10}%
  \BibitemOpen
  \bibfield  {author} {\bibinfo {author} {\bibfnamefont {J.~D.}\ \bibnamefont
  {Sau}}, \bibinfo {author} {\bibfnamefont {R.~M.}\ \bibnamefont {Lutchyn}},
  \bibinfo {author} {\bibfnamefont {S.}~\bibnamefont {Tewari}},\ and\ \bibinfo
  {author} {\bibfnamefont {S.}~\bibnamefont {Das~Sarma}},\ }\bibfield  {title}
  {\bibinfo {title} {Generic new platform for topological quantum computation
  using semiconductor heterostructures},\ }\href
  {https://doi.org/10.1103/PhysRevLett.104.040502} {\bibfield  {journal}
  {\bibinfo  {journal} {Phys. Rev. Lett.}\ }\textbf {\bibinfo {volume} {104}},\
  \bibinfo {pages} {040502} (\bibinfo {year} {2010})}\BibitemShut {NoStop}%
\bibitem [{\citenamefont {Alicea}(2010)}]{Alicea10}%
  \BibitemOpen
  \bibfield  {author} {\bibinfo {author} {\bibfnamefont {J.}~\bibnamefont
  {Alicea}},\ }\bibfield  {title} {\bibinfo {title} {Majorana fermions in a
  tunable semiconductor device},\ }\href
  {https://doi.org/10.1103/PhysRevB.81.125318} {\bibfield  {journal} {\bibinfo
  {journal} {Phys. Rev. B}\ }\textbf {\bibinfo {volume} {81}},\ \bibinfo
  {pages} {125318} (\bibinfo {year} {2010})}\BibitemShut {NoStop}%
\bibitem [{\citenamefont {Schnyder}\ \emph {et~al.}(2008)\citenamefont
  {Schnyder}, \citenamefont {Ryu}, \citenamefont {Furusaki},\ and\
  \citenamefont {Ludwig}}]{Schnyder08}%
  \BibitemOpen
  \bibfield  {author} {\bibinfo {author} {\bibfnamefont {A.~P.}\ \bibnamefont
  {Schnyder}}, \bibinfo {author} {\bibfnamefont {S.}~\bibnamefont {Ryu}},
  \bibinfo {author} {\bibfnamefont {A.}~\bibnamefont {Furusaki}},\ and\
  \bibinfo {author} {\bibfnamefont {A.~W.~W.}\ \bibnamefont {Ludwig}},\
  }\bibfield  {title} {\bibinfo {title} {Classification of topological
  insulators and superconductors in three spatial dimensions},\ }\href
  {https://doi.org/10.1103/PhysRevB.78.195125} {\bibfield  {journal} {\bibinfo
  {journal} {Phys. Rev. B}\ }\textbf {\bibinfo {volume} {78}},\ \bibinfo
  {pages} {195125} (\bibinfo {year} {2008})}\BibitemShut {NoStop}%
\bibitem [{\citenamefont {Kitaev}(2009)}]{Kitaev09}%
  \BibitemOpen
  \bibfield  {author} {\bibinfo {author} {\bibfnamefont {A.}~\bibnamefont
  {Kitaev}},\ }\bibfield  {title} {\bibinfo {title} {{Periodic table for
  topological insulators and superconductors}},\ }\href
  {https://doi.org/10.1063/1.3149495} {\bibfield  {journal} {\bibinfo
  {journal} {AIP Conf. Proc.}\ }\textbf {\bibinfo {volume} {1134}},\ \bibinfo
  {pages} {22} (\bibinfo {year} {2009})}\BibitemShut {NoStop}%
\bibitem [{\citenamefont {Qi}\ and\ \citenamefont {Zhang}(2011)}]{Qi11}%
  \BibitemOpen
  \bibfield  {author} {\bibinfo {author} {\bibfnamefont {X.-L.}\ \bibnamefont
  {Qi}}\ and\ \bibinfo {author} {\bibfnamefont {S.-C.}\ \bibnamefont {Zhang}},\
  }\bibfield  {title} {\bibinfo {title} {Topological insulators and
  superconductors},\ }\href {https://doi.org/10.1103/RevModPhys.83.1057}
  {\bibfield  {journal} {\bibinfo  {journal} {Rev. Mod. Phys.}\ }\textbf
  {\bibinfo {volume} {83}},\ \bibinfo {pages} {1057} (\bibinfo {year}
  {2011})}\BibitemShut {NoStop}%
\bibitem [{\citenamefont {Sato}\ and\ \citenamefont {Ando}(2017)}]{Sato17}%
  \BibitemOpen
  \bibfield  {author} {\bibinfo {author} {\bibfnamefont {M.}~\bibnamefont
  {Sato}}\ and\ \bibinfo {author} {\bibfnamefont {Y.}~\bibnamefont {Ando}},\
  }\bibfield  {title} {\bibinfo {title} {Topological superconductors: a
  review},\ }\href {https://doi.org/10.1088/1361-6633/aa6ac7} {\bibfield
  {journal} {\bibinfo  {journal} {Rep. Prog. Phys.}\ }\textbf {\bibinfo
  {volume} {80}},\ \bibinfo {pages} {076501} (\bibinfo {year}
  {2017})}\BibitemShut {NoStop}%
\bibitem [{\citenamefont {Read}\ and\ \citenamefont {Green}(2000)}]{Read00}%
  \BibitemOpen
  \bibfield  {author} {\bibinfo {author} {\bibfnamefont {N.}~\bibnamefont
  {Read}}\ and\ \bibinfo {author} {\bibfnamefont {D.}~\bibnamefont {Green}},\
  }\bibfield  {title} {\bibinfo {title} {Paired states of fermions in two
  dimensions with breaking of parity and time-reversal symmetries and the
  fractional quantum {H}all effect},\ }\href
  {https://doi.org/10.1103/PhysRevB.61.10267} {\bibfield  {journal} {\bibinfo
  {journal} {Phys. Rev. B}\ }\textbf {\bibinfo {volume} {61}},\ \bibinfo
  {pages} {10267} (\bibinfo {year} {2000})}\BibitemShut {NoStop}%
\bibitem [{\citenamefont {Murakami}\ and\ \citenamefont
  {Nagaosa}(2003)}]{Murakami03}%
  \BibitemOpen
  \bibfield  {author} {\bibinfo {author} {\bibfnamefont {S.}~\bibnamefont
  {Murakami}}\ and\ \bibinfo {author} {\bibfnamefont {N.}~\bibnamefont
  {Nagaosa}},\ }\bibfield  {title} {\bibinfo {title} {Berry phase in magnetic
  superconductors},\ }\href {https://doi.org/10.1103/PhysRevLett.90.057002}
  {\bibfield  {journal} {\bibinfo  {journal} {Phys. Rev. Lett.}\ }\textbf
  {\bibinfo {volume} {90}},\ \bibinfo {pages} {057002} (\bibinfo {year}
  {2003})}\BibitemShut {NoStop}%
\bibitem [{\citenamefont {Li}\ and\ \citenamefont
  {Haldane}(2018)}]{Li-Haldane18}%
  \BibitemOpen
  \bibfield  {author} {\bibinfo {author} {\bibfnamefont {Y.}~\bibnamefont
  {Li}}\ and\ \bibinfo {author} {\bibfnamefont {F.~D.~M.}\ \bibnamefont
  {Haldane}},\ }\bibfield  {title} {\bibinfo {title} {Topological nodal cooper
  pairing in doped weyl metals},\ }\href
  {https://doi.org/10.1103/PhysRevLett.120.067003} {\bibfield  {journal}
  {\bibinfo  {journal} {Phys. Rev. Lett.}\ }\textbf {\bibinfo {volume} {120}},\
  \bibinfo {pages} {067003} (\bibinfo {year} {2018})}\BibitemShut {NoStop}%
\bibitem [{\citenamefont {Lo}\ \emph {et~al.}(2022)\citenamefont {Lo},
  \citenamefont {Po},\ and\ \citenamefont {Nevidomskyy}}]{Lo22}%
  \BibitemOpen
  \bibfield  {author} {\bibinfo {author} {\bibfnamefont {C.~F.~B.}\
  \bibnamefont {Lo}}, \bibinfo {author} {\bibfnamefont {H.~C.}\ \bibnamefont
  {Po}},\ and\ \bibinfo {author} {\bibfnamefont {A.~H.}\ \bibnamefont
  {Nevidomskyy}},\ }\bibfield  {title} {\bibinfo {title} {Inherited topological
  superconductivity in two-dimensional dirac semimetals},\ }\href
  {https://doi.org/10.1103/PhysRevB.105.104501} {\bibfield  {journal} {\bibinfo
   {journal} {Phys. Rev. B}\ }\textbf {\bibinfo {volume} {105}},\ \bibinfo
  {pages} {104501} (\bibinfo {year} {2022})}\BibitemShut {NoStop}%
\bibitem [{\citenamefont {Lutchyn}\ \emph {et~al.}(2010)\citenamefont
  {Lutchyn}, \citenamefont {Sau},\ and\ \citenamefont {Sarma}}]{Lutchyn10}%
  \BibitemOpen
  \bibfield  {author} {\bibinfo {author} {\bibfnamefont {R.~M.}\ \bibnamefont
  {Lutchyn}}, \bibinfo {author} {\bibfnamefont {J.~D.}\ \bibnamefont {Sau}},\
  and\ \bibinfo {author} {\bibfnamefont {S.~D.}\ \bibnamefont {Sarma}},\
  }\bibfield  {title} {\bibinfo {title} {{Majorana Fermions and a Topological
  Phase Transition in Semiconductor-Superconductor Heterostructures}},\
  }\href@noop {} {\bibfield  {journal} {\bibinfo  {journal} {Phys. Rev. Lett.}\
  }\textbf {\bibinfo {volume} {105}},\ \bibinfo {pages} {077001} (\bibinfo
  {year} {2010})}\BibitemShut {NoStop}%
\bibitem [{\citenamefont {Oreg}\ \emph {et~al.}(2010)\citenamefont {Oreg},
  \citenamefont {Refael},\ and\ \citenamefont {von Oppen}}]{Oreg10}%
  \BibitemOpen
  \bibfield  {author} {\bibinfo {author} {\bibfnamefont {Y.}~\bibnamefont
  {Oreg}}, \bibinfo {author} {\bibfnamefont {G.}~\bibnamefont {Refael}},\ and\
  \bibinfo {author} {\bibfnamefont {F.}~\bibnamefont {von Oppen}},\ }\bibfield
  {title} {\bibinfo {title} {Helical liquids and majorana bound states in
  quantum wires},\ }\href {https://doi.org/10.1103/PhysRevLett.105.177002}
  {\bibfield  {journal} {\bibinfo  {journal} {Phys. Rev. Lett.}\ }\textbf
  {\bibinfo {volume} {105}},\ \bibinfo {pages} {177002} (\bibinfo {year}
  {2010})}\BibitemShut {NoStop}%
\bibitem [{\citenamefont {Qi}\ \emph {et~al.}(2006)\citenamefont {Qi},
  \citenamefont {Wu},\ and\ \citenamefont {Zhang}}]{QWZ}%
  \BibitemOpen
  \bibfield  {author} {\bibinfo {author} {\bibfnamefont {X.-L.}\ \bibnamefont
  {Qi}}, \bibinfo {author} {\bibfnamefont {Y.-S.}\ \bibnamefont {Wu}},\ and\
  \bibinfo {author} {\bibfnamefont {S.-C.}\ \bibnamefont {Zhang}},\ }\bibfield
  {title} {\bibinfo {title} {Topological quantization of the spin hall effect
  in two-dimensional paramagnetic semiconductors},\ }\href
  {https://doi.org/10.1103/PhysRevB.74.085308} {\bibfield  {journal} {\bibinfo
  {journal} {Phys. Rev. B}\ }\textbf {\bibinfo {volume} {74}},\ \bibinfo
  {pages} {085308} (\bibinfo {year} {2006})}\BibitemShut {NoStop}%
\bibitem [{\citenamefont {Fu}\ and\ \citenamefont {Kane}(2008)}]{Fu08}%
  \BibitemOpen
  \bibfield  {author} {\bibinfo {author} {\bibfnamefont {L.}~\bibnamefont
  {Fu}}\ and\ \bibinfo {author} {\bibfnamefont {C.~L.}\ \bibnamefont {Kane}},\
  }\bibfield  {title} {\bibinfo {title} {{Superconducting Proximity Effect and
  Majorana Fermions at the Surface of a Topological Insulator}},\ }\href
  {https://doi.org/10.1103/PhysRevLett.100.096407} {\bibfield  {journal}
  {\bibinfo  {journal} {Phys. Rev. Lett.}\ }\textbf {\bibinfo {volume} {100}},\
  \bibinfo {pages} {096407} (\bibinfo {year} {2008})}\BibitemShut {NoStop}%
\bibitem [{\citenamefont {Groth}\ \emph {et~al.}(2014)\citenamefont {Groth},
  \citenamefont {Wimmer}, \citenamefont {Akhmerov},\ and\ \citenamefont
  {Waintal}}]{Kwant}%
  \BibitemOpen
  \bibfield  {author} {\bibinfo {author} {\bibfnamefont {C.~W.}\ \bibnamefont
  {Groth}}, \bibinfo {author} {\bibfnamefont {M.}~\bibnamefont {Wimmer}},
  \bibinfo {author} {\bibfnamefont {A.~R.}\ \bibnamefont {Akhmerov}},\ and\
  \bibinfo {author} {\bibfnamefont {X.}~\bibnamefont {Waintal}},\ }\bibfield
  {title} {\bibinfo {title} {Kwant: a software package for quantum transport},\
  }\href {https://doi.org/10.1088/1367-2630/16/6/063065} {\bibfield  {journal}
  {\bibinfo  {journal} {New Journal of Physics}\ }\textbf {\bibinfo {volume}
  {16}},\ \bibinfo {pages} {063065} (\bibinfo {year} {2014})}\BibitemShut
  {NoStop}%
\end{thebibliography}%

\end{document}